# Hybrid quantum simulation of ultraweak bond-quadrupolar anisotropy in a spin-1/2 antiferromagnet

Ki Won Jeong[*], Jae Yeon Seo[*], Sunghyun Lim, Jae Min Hong, Hyeonjun Ryu, Jongseok Byeon, Kyungsun Moon, Nara Lee, and Young Jai Choi

Department of Physics, Yonsei University, Seoul 03722, Korea

*These authors contributed equally to this work.

Correspondence: kmoon@yonsei.ac.kr; eland@yonsei.ac.kr; phylove@yonsei.ac.kr

## Abstract

Simulating an ordered magnet on quantum hardware with only a few qubits requires accounting for both local spin correlations and long-range magnetic order. In the quasi-one-dimensional spin-1/2 antiferromagnet $CuSb_2O_6$, we combine pair-correlated states on the dominant exchange bonds with self-consistent magnetic embedding through boundary moments representing the surrounding order. At matched internal couplings, isolated and embedded clusters of up to twelve spins exhibit strong pair correlations, but only the embedded clusters retain appreciable zero-field local moments. We encode the ultraweak magnetocrystalline anisotropy that selects spin orientation on the same qubits through three bond-quadrupolar operators allowed by monoclinic symmetry within a uniform bond model. With an easy-axis anisotropy coefficient only 0.0065% of the dominant exchange, the four-spin model reproduces the 90° spin flop. Calibrated to easy-axis magnetization, the same Hamiltonian reproduces the angular torque profile without refitting. Despite the large reorientation, the moments remain nearly antiparallel, leaving only a small net magnetization. In finite-shot simulations, maximum-likelihood quantum amplitude estimation resolves this signal more accurately than direct sampling at the budgets tested. To reduce circuit depth, we prepare selected amplified states without sequential Grover operations using a recurrence informed by known expectation values. Four-qubit measurements on a superconducting processor recover the rise in magnetization across the spin flop. This framework connects material symmetry, quantum correlations, and magnetic embedding to experimentally accessible responses in spin-1/2 magnets.

# I. INTRODUCTION

Quantum computers can represent quantum many-body states directly,[1-6] and the variational quantum eigensolver (VQE) uses parameterized circuits to approximate ground states of many-body Hamiltonians.[7-11] In a spin-1/2 magnet, the direct mapping of one spin to one qubit makes a selected cluster a natural unit for simulation.[12-15] Cluster methods can also incorporate the influence of the surrounding lattice.[12-14] For a real magnet, the choice is which spins to treat together on qubits and how to represent the magnetic environment of that cluster. A small isolated cluster may describe short-range quantum correlations yet miss features of the field response that depend on long-range magnetic order.

$CuSb_2O_6$ brings this problem into focus because two very different energy scales govern its magnetic response. The dominant antiferromagnetic exchange follows diagonal Cu–O–O–Cu paths, forming quasi-one-dimensional spin-1/2 chains.[16-19] Below the Néel temperature, the chains participate in long-range magnetic order.[20] The strong exchange favors antiparallel alignment of neighboring spins along a chain, whereas the much weaker magnetocrystalline anisotropy (MCA) selects the orientation of those spins relative to the crystal. A field applied along the easy axis can therefore reorient the staggered moments while neighboring spins on a strong bond remain nearly antiparallel.[21] Easy-axis magnetization identifies the field at which the spins reorient,[22,23] while magnetic torque probes their directional response as the field rotates.[21]

Here we develop a material-specific hybrid quantum simulation framework that uses the exchange paths and crystal symmetry of $CuSb_2O_6$ to construct an embedded spin Hamiltonian. A pair-correlated variational state allows entanglement on the dominant diagonal bonds.[24,25] Self-consistent boundary moments represent the surrounding magnetic order and are updated from the spin expectation values of the cluster. For spin-1/2, a quadratic single-ion anisotropy term is proportional to the identity and cannot select an easy axis. Spin–orbit coupling, however, can make the exchange energy of an antiparallel spin pair depend on its orientation relative to the crystal axes.[16-19] We represent this directional dependence on the dominant diagonal bonds using three bond-quadrupolar operators allowed by monoclinic symmetry within a uniform symmetric bond model. Their effective coefficients incorporate orbital-mediated contributions,[26,27] so the anisotropy and exchange act directly on the same spin qubits without additional orbital qubits.

Two comparisons test the framework. At each cluster size, removing the embedding at fixed internal couplings leaves strong pair correlations but nearly vanishing zero-field local moments. The Hamiltonian calibrated to easy-axis magnetization also reproduces the angular torque profile without further fitting. Although the staggered moments reorient at the spin flop, their projections along the field nearly cancel. We therefore compare maximum-likelihood quantum amplitude estimation with direct sampling in finite-shot simulations and test amplified readout at selected fields on a superconducting processor. $CuSb_2O_6$ thus provides a material test of whether a small quantum cluster embedded in an ordered magnetic environment can reproduce a response governed by ultraweak anisotropy while retaining strong local correlations.

## II. HYBRID QUANTUM SIMULATION OF $CuSb_2O_6$

### A. Magnetic exchange network and ordered spin configuration

$CuSb_2O_6$ crystallizes in a trirutile structure and undergoes a tetragonal-to-monoclinic transition near 380 K.[17,28,29] The low-temperature phase belongs to the monoclinic space group $P2_1/n$ and exhibits crystallographic twins associated with different orientations of the distorted $CuO_6$ octahedra.[16,17,28,30] Although the $Cu^{2+}$ ions form a nearly square spin-1/2 network within the $ab$ plane, the orbital character and ligand geometry favor a Cu–O–O–Cu exchange path along one diagonal of each layer [Fig. 1(a)].[16,31] The broad susceptibility maximum near 60 K is consistent with short-range correlations along these chains, whereas the anomaly at $T_{\mathrm{N}} =$ 8.5 K marks the onset of long-range order.[17,18,20,32] Appendix A describes the twin orientations and susceptibility measurements [Figs. 6 and 7].

In Fig. 1(a), $J_{ab}$ denotes the dominant antiferromagnetic exchange along one diagonal, while $J'_{ab}$ denotes an effective antiferromagnetic coupling along the other diagonal. The stronger ferromagnetic coupling along $b$ ($\lfloor J_b \rfloor > \lfloor J_a \rfloor$) favors the arrangement in which neighboring spins are parallel along $b$ and antiparallel along $a$. MCA selects the $b$ axis as the preferred direction of the ordered moments in the majority twin.[30]

### B. Bond-quadrupolar encoding of magnetocrystalline anisotropy

The dominant diagonal exchange in $CuSb_2O_6$ favors antiparallel spins along the chains. Its isotropic part fixes no preferred spin direction, but spin–orbit coupling can make the superexchange energy depend on the orientation of the spin pair relative to the crystal axes.[33,34] In $CuSb_2O_6$, electronic-structure calculations link the dominant exchange path to competition between Cu $e_g$ orbitals and identify spin–orbit coupling as a possible source of exchange anisotropy.[16,35] Including symmetric anisotropic exchange also improves the description of the angular dependence of the electron spin resonance linewidth in this material.[22] We model this directional interaction on the dominant diagonal bonds, which connect sites $(1,2)$ and $(3,4)$ in the four-spin cluster [Fig. 1(a)]. For spin-1/2 systems, the conventional single-ion anisotropy term $D(S_i^z)^2 = DI/4$ is constant and cannot select a preferred spin direction. In contrast, the symmetric traceless component of the exchange interaction distinguishes the orientation of a spin pair relative to the crystal axes. We represent this part using bond-quadrupolar operators.

Monoclinic symmetry constrains the form of these operators on the dominant diagonal bonds [Fig. 1(b)]. We use a fixed Cartesian spin frame with $Y//b$ and assign a common symmetric exchange tensor to all symmetry-related strong bonds. The rotational part of the $2_1$ screw changes the signs of $X$ and $Z$ while preserving $Y$. Within this uniform-tensor model, the allowed symmetric bilinears are $XX$, $YY$, $ZZ$, and $XZ + ZX$, where each product acts on the two spins of a bond. Absorbing the isotropic part into the Heisenberg exchange leaves three independent anisotropy terms. We define $Q_1$, $Q_2$ and $Q_3$ by summing $XX - YY$, $XZ + ZX$, and $2ZZ - XX - YY$, respectively, over the strong bonds inside the cluster. The resulting MCA Hamiltonian is

$$H_{\mathrm{MCA}} = K_1 Q_1 + K_2 Q_2 + K_3 Q_3. \tag{1}$$

For a collinear antiferromagnetic pair, $K_1 < 0$ favors alignment along $Y//b$ over $X$. The $K_2$ term gives a monoclinic correction by mixing the $X$ and $Z$ spin components, while $K_3$ distinguishes $Z$ from the $XY$ plane. Crystal symmetry constrains the operator basis, while the effective coefficients incorporate orbital mixing, spin–orbit coupling, and the local ligand environment.[26,27] We determine these coefficients by calibration to magnetization. The dominant exchange and the much weaker MCA thus act on the same pairs of spin qubits without auxiliary orbital qubits. Appendix B gives the full cluster Hamiltonian and shows that $Q_1$, $Q_2$ and $Q_3$ span the uniform symmetric traceless anisotropy on the selected bonds.

## C. Pair-correlated ansatz and self-consistent magnetic embedding

Figure 1(c) shows how the four-spin cluster is coupled to the surrounding ordered crystal. Each $Cu^{2+}$ spin inside the cluster is represented by one qubit. For an exchange bond crossing the cluster boundary, the interior spin remains a quantum operator and the exterior spin is represented by its sublattice moment.[36,37] The effective Hamiltonian is

$$\mathcal{H} = H_c + H_{\mathrm{emb}}[\boldsymbol{m}], \tag{2}$$

where $H_c$ contains the internal exchange, Zeeman, and bond-quadrupolar anisotropy terms. The embedding term $H_{\mathrm{emb}}$ couples the cluster spins to the surrounding moments $\boldsymbol{m}$ without requiring additional qubits for the environment.

The variational circuit in Fig. 2 allows entanglement on the two dominant diagonal bonds. On each bond $p$, the circuit prepares the pair state

$$\left|\chi_p\right\rangle = \cos\frac{\alpha_p}{2}|01\rangle - e^{i\delta_p}\sin\frac{\alpha_p}{2}|10\rangle. \tag{3}$$

The pair angle $\alpha_p$ controls both the degree of entanglement and the magnitude of each local moment. Before the local rotations, $\alpha_p = 0$ gives an antiparallel product state, while $\alpha_p = \pi/2$ and $\delta_p = 0$ give a singlet. For a given $\alpha_p$, the single-qubit rotations set the directions of the local moments relative to the crystal axes. The Hamiltonian couples the two pairs through exchange, but the variational state contains entanglement only within each pair.

At each applied field, the inner VQE loop minimizes the cluster energy at fixed boundary moments (Fig. 2). The lower panel of Fig. 1(c) illustrates how the variational energy converges as the circuit parameters are optimized. The outer loop then updates the boundary moments from the corresponding cluster spin expectation values. The upper panel of Fig. 1(c) illustrates convergence of a boundary moment over successive updates. At self-consistency, each input boundary moment agrees with its cluster estimate. The embedding therefore responds both to changes in moment magnitude due to pair entanglement and to rotation of the moments in an applied field. Appendix C gives the details of the variational optimization and the self-consistent update of the boundary moments.

## III. SPIN-FLOP RESPONSE AND AMPLIFIED READOUT OF MAGNETIZATION

### A. Easy-axis spin flop and energy balance

Using the self-consistent four-spin states obtained in Sec. II.C, we calculate the magnetization $M_b$ for a field applied along the easy *b* axis and calibrate the model to the data measured at 2 K [Figs. 3(a) and 3(b)]. The calculated magnetization includes contributions from the majority and minority twins with weights of 0.85 and 0.15, respectively (Appendix A). The statevector result reproduces the spin-flop near 1.2 T and the approximately linear increase in $M_b$ above the transition. Even at 5 T, $M_b$ reaches only about 0.025 $\mu_B$ per formula unit. The calculated spin configurations illustrate the origin of this small signal. Across the spin flop, the staggered moments turn from the *b* axis toward the transverse in-plane direction while neighboring spins on each dominant diagonal bond remain nearly antiparallel. Their slight canting toward the field produces the net magnetization along *b*.

The energy decomposition for the majority twin shows why this reorientation becomes favorable [Figs. 3(c) and 3(d)]. Rotating the moments away from the easy axis raises the MCA energy, and canting the spins costs exchange energy. Above the spin-flop, the decrease in Zeeman energy outweighs both costs. The fitted coefficient $K_1$ favors the *b* axis even though its magnitude is only 0.0065% of the dominant exchange $J_{ab}$ in the Hamiltonian normalization of Appendix B. The lattice energy per spin $e_{\mathrm{latt}}$ counts each shared boundary bond once, as defined in Eq. (C5).

The two strong bonds have the same optimized pair angle, with $\alpha_p$ close to $46°$ on both sides of the spin-flop [Fig. 3(d), inset]. This corresponds to a local moment magnitude of approximately 0.35 in spin units, compared with 0.5 for a fully polarized spin-1/2 (Appendix C). Above the spin-flop, $\alpha_p$ decreases slightly, indicating a small reduction in pair entanglement and a corresponding increase in the local moment. The main change at the transition is thus a reorientation of the local moments. Their magnitudes remain appreciable, but their projections along the field nearly cancel.

## B. Magnetization readout with quantum amplitude estimation

This near cancellation makes $M_b$ difficult to resolve by direct sampling, even when the variational state is fixed. Figure 3(a) compares direct sampling and maximum-likelihood quantum amplitude estimation (QAE) for the same optimized states, in finite-shot Aer simulations. Both methods reconstruct $M_b$ from the spin projections along *b*. Near the spin flop, the scatter in the directly sampled magnetization is comparable to the signal itself. At the measurement budgets examined, the QAE estimates follow the statevector reference more closely and resolve the rise in $M_b$ across the transition.

Maximum-likelihood QAE combines measurements without amplification $(k = 0)$ with measurements at several Grover powers $k$.[38,39] Sequentially applying the Grover operator produces increasingly deep circuits. For the four-qubit processor measurements, we first evaluate the target Pauli expectation value from the optimized variational state. We use this reference value in a recurrence to construct a circuit for each selected amplification power (Appendix D). We then run these circuits on the quantum processor and reconstruct the Pauli expectation value by maximum-likelihood estimation from the measured outcome counts. The schedule includes seven amplification stages ($L = 7$) in addition to the unamplified setting and reaches $k = 64$ without executing 64 sequential Grover iterations. Both the device-noise simulation and the measurements on *ibm_phoenix* [40] capture the overall rise in $M_b$ across the spin flop, although individual processor estimates deviate from the statevector reference [Fig. 3(e)].

Figure 3(f) shows the root-mean-square error (RMSE) in $M_b$ relative to the statevector reference over the same set of magnetic fields. The horizontal axis gives the equivalent sequential-query count $N_q$. For direct sampling, $N_q$ increases by taking more shots of the unamplified state. Along each colored QAE curve, the number of shots per setting, $N_{\text{shot}}$, is held fixed and $N_q$ increases by adding higher Grover powers. Over the range shown, the RMSE generally falls more rapidly along the QAE curves than for direct sampling. The dashed lines indicate the ${N_q}^{-1/2}$ reference for direct sampling and the ${N_q}^{-1}$ dependence that the ideal local uncertainty bound can approach as the amplification schedule is extended at fixed $N_{\text{shot}}$.[38,39] These are theoretical reference slopes, not fits to the processor data (Appendix D, Sec. 3). For the reported QAE magnetization curves, we use $N_{\text{shot}} = 10{,}000$ per setting. At $L = 7$, this gives 80,000 circuit executions per target observable across the eight settings.

## IV. CLUSTER SIZE DEPENDENCE OF MAGNETIZATION AND PAIR CORRELATIONS

Having established the spin-flop response of the four-spin cluster, we examine whether the response persists when more spins along the diagonal chains are treated explicitly. We extend the embedded cluster from four to eight and twelve spins while retaining its coupling to the surrounding magnetic environment [Fig. 4(a)]. At each size, we recalibrate the three anisotropy coefficients $K_1$, $K_2$, $K_3$ and the effective exchange $J'_{ab}$ along the weaker diagonal to the magnetization data. Both larger clusters reproduce the spin flop and the approximately linear increase in $M_b$ above the transition [Figs. 4(b) and 4(c)].

To determine what the pair-correlated ansatz contributes, we compare it with a product-state ansatz at zero field using the same Hamiltonian parameters for both states at each cluster size. Allowing entanglement on the dominant bonds lowers the lattice energy per spin $e_{\text{latt}}$ for all three cluster sizes [Fig. 4(d)]. The origin of this energy gain is evident in the strong-bond correlation $\langle \boldsymbol{S}_1 \cdot \boldsymbol{S}_2 \rangle$ [Fig. 4(e)]. The antiparallel product state gives $-1/4$, the lowest value possible for a separable spin-1/2 pair. The pair-correlated ansatz gives approximately $-0.61$ for four spins and $-0.58$ for eight and twelve spins. The correlation therefore remains well below the separability bound even as the cluster is enlarged.

A separate comparison identifies what the magnetic environment contributes. At each cluster size, we remove $H_{\mathrm{emb}}$ without changing the internal couplings or refitting the model (Appendix E, Fig. 9). In the isolated four-spin cluster, the strong-bond correlation approaches the singlet value of $-3/4$ [Fig. 9(b)]. The zero-field local moment $|\langle \boldsymbol{S}_1 \rangle|$ remains below $10^{-3}$ in all three isolated clusters [Fig. 9(c)]. With embedding, the same site retains a moment of about 0.35 for four spins and 0.31 for twelve spins [Fig. 4(f)]. Strong antiferromagnetic correlations thus persist without embedding, while the magnetic environment allows them to coexist with appreciable local moments.

In the four-spin cluster, the exchange $J'_{ab}$ along the weaker diagonal contributes to the boundary field that favors a finite local moment [Eq. (C3)]. Its fitted value decreases from 0.92 meV for four spins to 0.62 meV for eight spins and 0.47 meV for twelve spins [Fig. 4(g)]. The larger clusters thus reproduce the measured magnetization with a smaller effective $J'_{ab}$. Because the anisotropy coefficients are also recalibrated at each size, this trend does not independently determine the microscopic value of $J'_{ab}$ in $CuSb_2O_6$.

## V. ANGULAR MAGNETIC TORQUE AS A TEST OF THE CALIBRATED HAMILTONIAN

We test the directional response of the four-spin Hamiltonian calibrated to the easy-axis magnetization in Fig. 3 by comparing its predicted torque with experiment, without further fitting. Magnetic torque probes the component of the net magnetization perpendicular to the applied field.[23,30] Figure 5 compares the calculated and measured torque as the field rotates in the *bc* plane at 1 and 1.5 T, below and above the easy-axis spin-flop field, respectively. We calculate the torque as $\boldsymbol{\tau} = \boldsymbol{M} \times \boldsymbol{H}$, with the field angle $\theta_H$ measured from *b* toward *c*. At each angle, the cluster state and boundary moments are determined self-consistently (Appendices B and C).

At 1 T, both the calculated and measured torque vary nearly sinusoidally [Fig. 5(a)]. In the calculated spin configurations, the staggered moments remain predominantly along *b* as the field rotates. Their small canting produces a net magnetization directed mainly toward $c$ at intermediate angles. For $H//c$, the net magnetization aligns with the field and the calculated torque vanishes, even though the individual spins remain nearly antiparallel along $b$. The sign reversal near $\theta_H = 90°$ separates the broad negative minimum and positive maximum seen in both curves.

At 1.5 T, the clearest change is the sharper angular variation on either side of the broad extrema [Fig. 5(b)]. For $H//b$, the staggered moments are in the spin-flop configuration and the net magnetization lies along the field. As the field rotates away from $b$, the calculated staggered moments turn back toward the $b$ axis as the torque drops to a broad negative minimum. Both the measured and calculated torque then change sign near 90°, reach a broad positive maximum, and fall as the field approaches $-b$. The magnetization-calibrated Hamiltonian thus captures how the angular torque profile changes across the easy-axis spin-flop field.

## VI. DISCUSSION

In $CuSb_2O_6$, strong antiferromagnetic exchange keeps neighboring spins on the diagonal chains nearly antiparallel even as a magnetic field reorients them relative to the crystal. The four-spin model captures this separation of roles by treating correlations on the dominant bonds explicitly and encoding the much weaker directional interaction on those same bonds. The easy-axis anisotropy coefficient is only 0.0065% of the dominant exchange, yet it helps select the spin orientation. Once calibrated to the easy-axis magnetization, the same Hamiltonian reproduces the main features of the angular torque response without further fitting.

The comparison with isolated clusters separates the role of the magnetic environment from that of correlations on the dominant bonds. At the same internal couplings, removing the embedding leaves strong antiferromagnetic pair correlations but nearly vanishing zero-field local moments. With embedding, the local moments remain appreciable while the bond correlation stays below the separable-state bound. Across the three cluster sizes studied, the environment thus allows the same spins to carry ordered moments while remaining entangled on a strong bond.

Reproducing the local spin configuration and resolving its small net magnetization are distinct tasks. Because the local moments nearly cancel, direct sampling can obscure the change in magnetization at the spin flop even when the variational state is fixed. In finite-shot simulations, maximum-likelihood QAE reduced magnetization error relative to direct sampling at the budgets tested. On the processor, amplified readout of selected four-qubit states prepared using known target values resolved the rise in magnetization across the spin flop.

$CuSb_2O_6$ illustrates how a limited qubit register can represent strong local correlations within an ordered magnetic environment. For other spin-1/2 magnets, the exchange network and crystal symmetry provide a starting point for choosing the spins and interactions to encode. At fixed couplings, one could test separately how enlarging the cluster and allowing entanglement between pairs affect agreement with experiment. The broader opportunity is to use magnetic measurements to determine how much of a real material must be treated explicitly on qubits to capture its magnetic response.

## Acknowledgements

This work was supported by the National Research Foundation of Korea (NRF) through grants NRF-2022M3K2A108385813, RS-2023-00257561, RS-2025-09192968, RS-2025-25443863, RS-2025-16070108 and RS-2025-25421723, and by the Yonsei Quantum Computing Supporting Program of 2024 (2024-12-0254). We acknowledge the Yonsei University Quantum Computing Project Group for providing support and access to the Quantum System One (Nighthawk r2 Processor), which is operated at Yonsei University.

## Author contributions

K. M., N. L. and Y. J. C. initiated and supervised the project. J. Y. S. synthesized the single crystals. J. Y. S., J. M. H., and N. L. performed measurements of physical properties. K. W. J., S. L., H. J. R., J. S. B. and K. M. carried out the quantum computations. K. W. J., J. Y. S., K. M., N. L., and Y. J. C. analyzed the data and prepared the manuscript. All authors have read and approved the final version of the manuscript.

## Competing interests

The authors declare no competing interests.

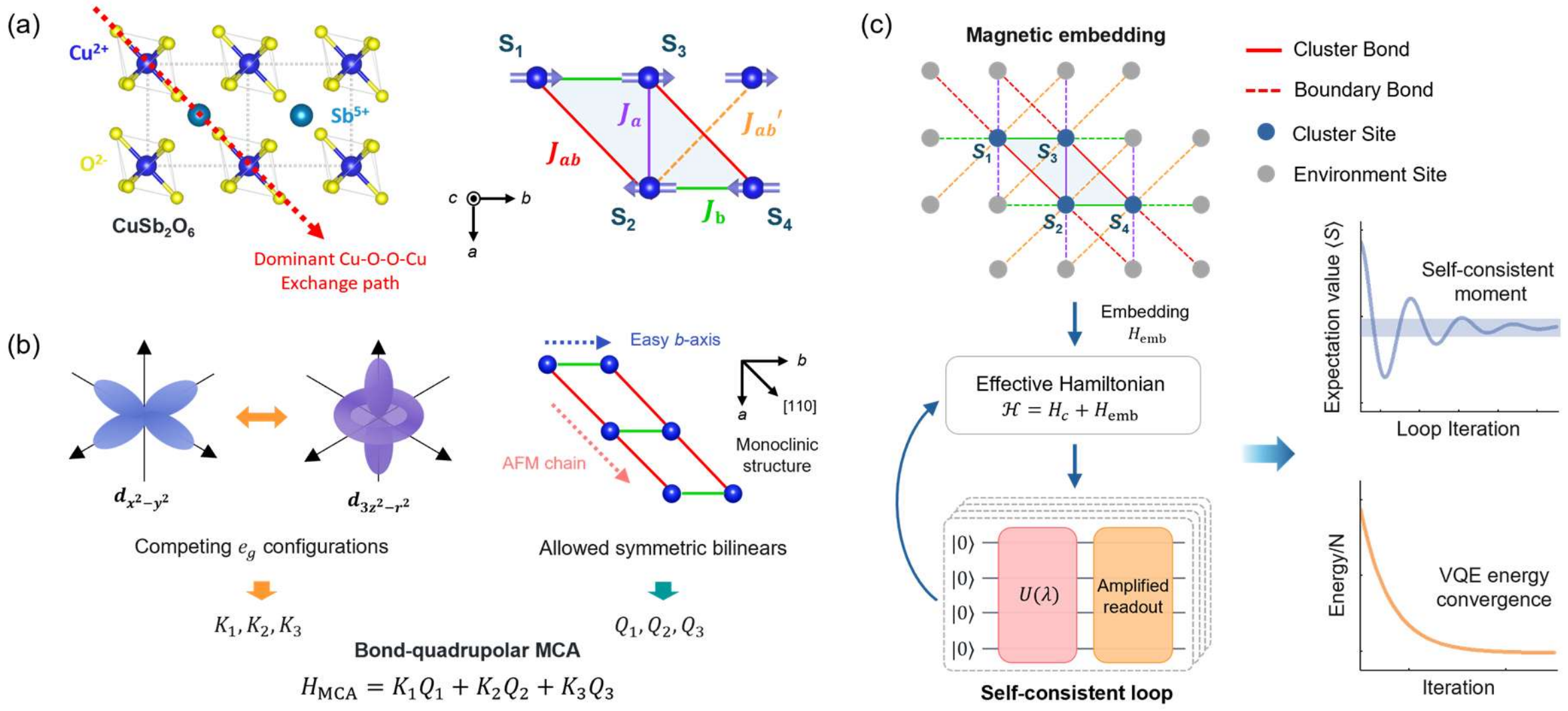

FIG. 1. Exchange paths, bond-quadrupolar anisotropy, and self-consistent magnetic embedding in $CuSb_2O_6$. (a) The dominant antiferromagnetic exchange $J_{ab}$ follows diagonal Cu–O–O–Cu paths and forms spin-1/2 chains. The exchange network also includes $J'_{ab}$ along the other diagonal and $J_a$ and $J_b$ along the crystallographic $a$ and $b$ axes. In the ordered configuration shown, the moments point along the easy $b$ axis. Neighbors are parallel across $b$ -axis bonds and antiparallel across $a$-axis bonds and along the dominant diagonal chains. (b) Within the uniform symmetric bond model, monoclinic symmetry allows three independent bond-quadrupolar operators $Q_1$, $Q_2$, $Q_3$ on the dominant bonds. Their effective coefficients $K_1$, $K_2$, $K_3$ incorporate orbital-mediated contributions and are calibrated to magnetization. The dotted arrows distinguish the diagonal chain direction from the easy spin axis. (c) Four cluster spins (blue) interact through internal bonds (solid lines) and couple to environment moments (gray sites) through boundary bonds (dashed lines). The pair-correlated cluster state is optimized for $\mathcal{H} = H_c + H_{\mathrm{emb}}$ at fixed boundary moments. The resulting cluster moments are then used to update $H_{\mathrm{emb}}$ until self-consistency is reached. The two traces illustrate convergence of a boundary moment in the outer loop and of the variational energy in the inner loop.

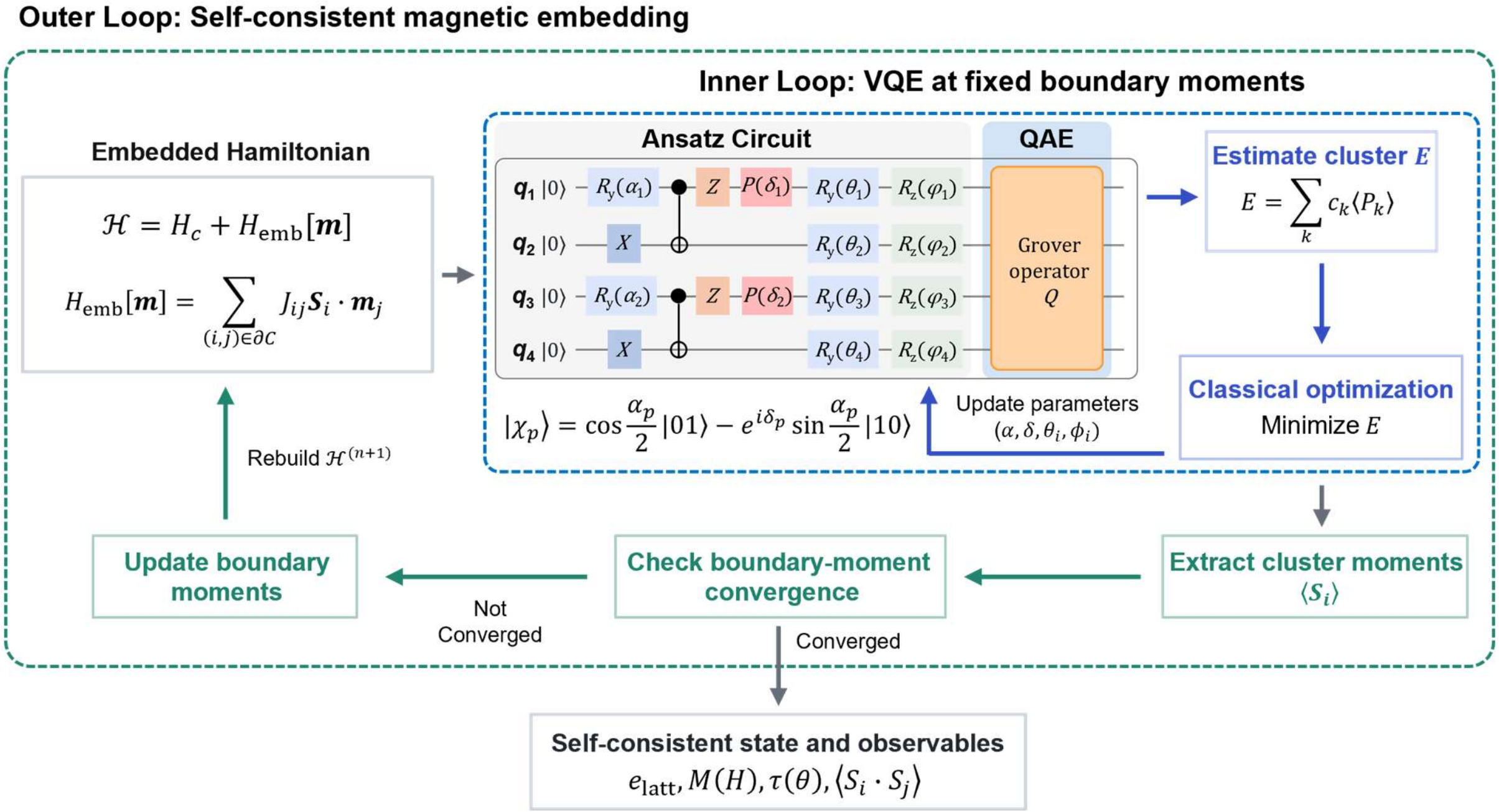

FIG. 2. Hybrid variational simulation with self-consistent magnetic embedding. At fixed boundary moments $\boldsymbol{m}$, the inner loop uses the variational quantum eigensolver (VQE) to minimize the energy of the embedded Hamiltonian $\mathcal{H} = H_c + H_{\mathrm{emb}}[\boldsymbol{m}]$. The four-qubit circuit prepares a pair state $|\chi_p\rangle$ on each of the two dominant bonds, $(1,2)$ and $(3,4)$. For each pair $p$, the angle $\alpha_p$ controls the degree of entanglement and $\delta_p$ sets the relative phase between the two basis states. Local rotations set the spin directions. A classical optimizer updates the circuit parameters using the cluster energy $E = \sum_k c_k \langle P_k \rangle$, where $P_k$ are Pauli strings. The quantum amplitude estimation (QAE) block denotes amplified readout for selected variational states. After the inner loop converges, the outer loop updates the boundary moments from the corresponding cluster spin expectation values and rebuilds $H_{\mathrm{emb}}$. Iteration continues until the input boundary moments agree with their cluster estimates. The converged state gives the lattice energy per spin $e_{\mathrm{latt}}$, magnetization, magnetic torque, and spin correlations.

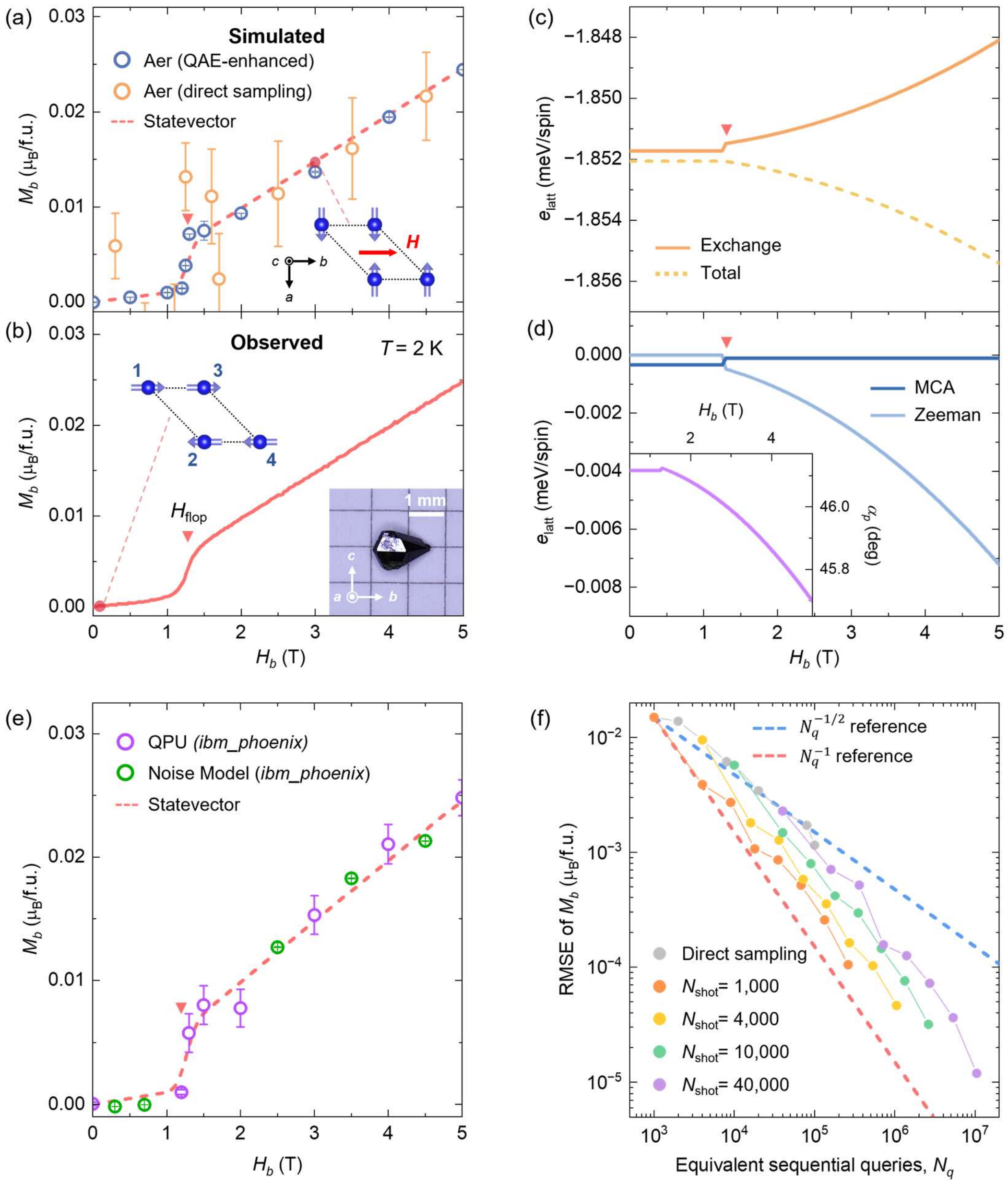

FIG. 3. Easy-axis spin flop and amplified readout of magnetization in $CuSb_2O_6$. (a) Magnetization $M_b$ of the embedded four-spin cluster for a field $H_b$ applied along the easy $b$ axis. Blue and orange circles show finite-shot Aer estimates obtained with maximum-likelihood quantum amplitude estimation (QAE) and direct sampling, respectively. The red dashed curve is the statevector reference. (b) Magnetization measured at 2 K. The spin schematics in (a) and (b) show the calculated configurations above and below the spin flop, respectively. Inverted triangles mark the spin-flop field. The photograph shows the crystal orientation. (c) Exchange contribution to the lattice energy per spin $e_{\text{latt}}$ and the total energy per spin. (d) Magnetocrystalline anisotropy (MCA) and Zeeman contributions. The inset shows

the optimized pair angle $\alpha_p$, which is the same for both dominant bonds. (e) Magnetization reconstructed at selected fields on the *ibm_phoenix* processor and with its noise model. The red dashed curve is the same statevector reference as in (a). Error bars in (a) and (e) indicate one standard deviation. (f) Root-mean-square error (RMSE) of $M_b$ relative to the statevector reference as a function of the equivalent sequential query count $N_q$. Gray points show direct sampling. Along each colored QAE curve, the number of shots per amplification setting, $N_{\text{shot}}$, is fixed as successively higher Grover powers are included. Dashed lines indicate the reference slopes ${N_q}^{-1/2}$ and ${N_q}^{-1}$.

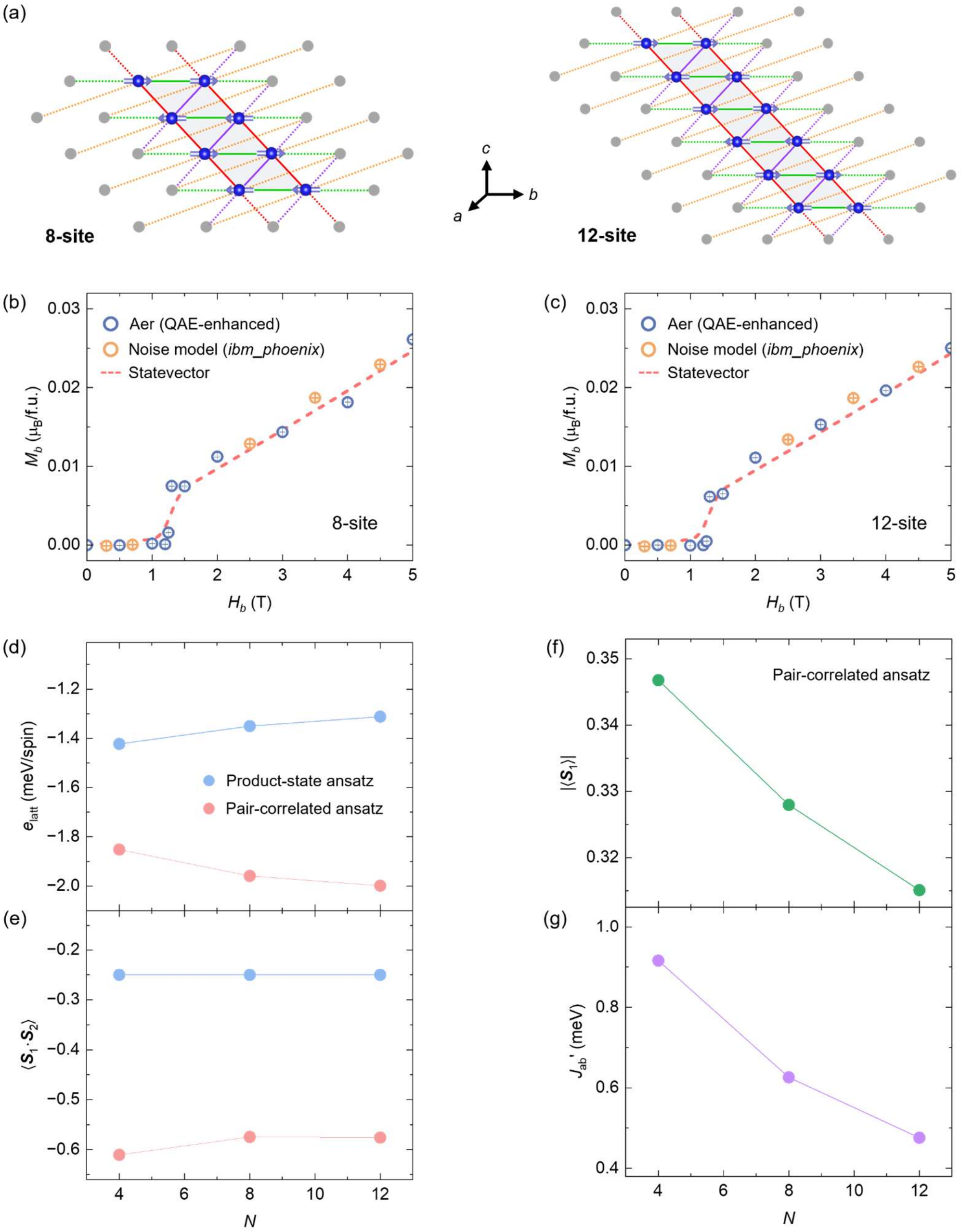

FIG. 4. Magnetization and pair correlations in embedded spin clusters of different sizes. (a) Eight- and twelve-site clusters with their magnetic environments. Blue and gray circles denote cluster and environment sites, respectively. Solid lines connect sites within the cluster, and dotted lines mark exchange bonds across its boundary. (b),(c) Easy-axis magnetization $M_b$ as a function of field $H_b$ for the eight- and twelve-site clusters, respectively. Blue and orange circles show estimates from QAE-enhanced Aer simulations and simulations with the *ibm_phoenix* noise model. Red dashed lines show the corresponding statevector results. (d),(e) Zero-field lattice energy per spin $e_{\mathrm{latt}}$ and spin correlation $\langle \boldsymbol{S}_1 \cdot \boldsymbol{S}_2 \rangle$ on a dominant bond for $N = 4, 8$ and $12$. At each size, the product-state and pair-correlated ansatz are compared using

the same Hamiltonian parameters. The pair-correlated state has lower energy and a bond correlation below the spin-1/2 separability bound of $-1/4$ at all three sizes. (f),(g) Zero-field local moment $|\langle \boldsymbol{S}_1 \rangle|$ and fitted exchange $J'_{ab}$ along the weaker diagonal for the pair-correlated ansatz. The anisotropy coefficients $K_1$, $K_2$, $K_3$ and $J'_{ab}$ were fitted to magnetization separately at each cluster size.

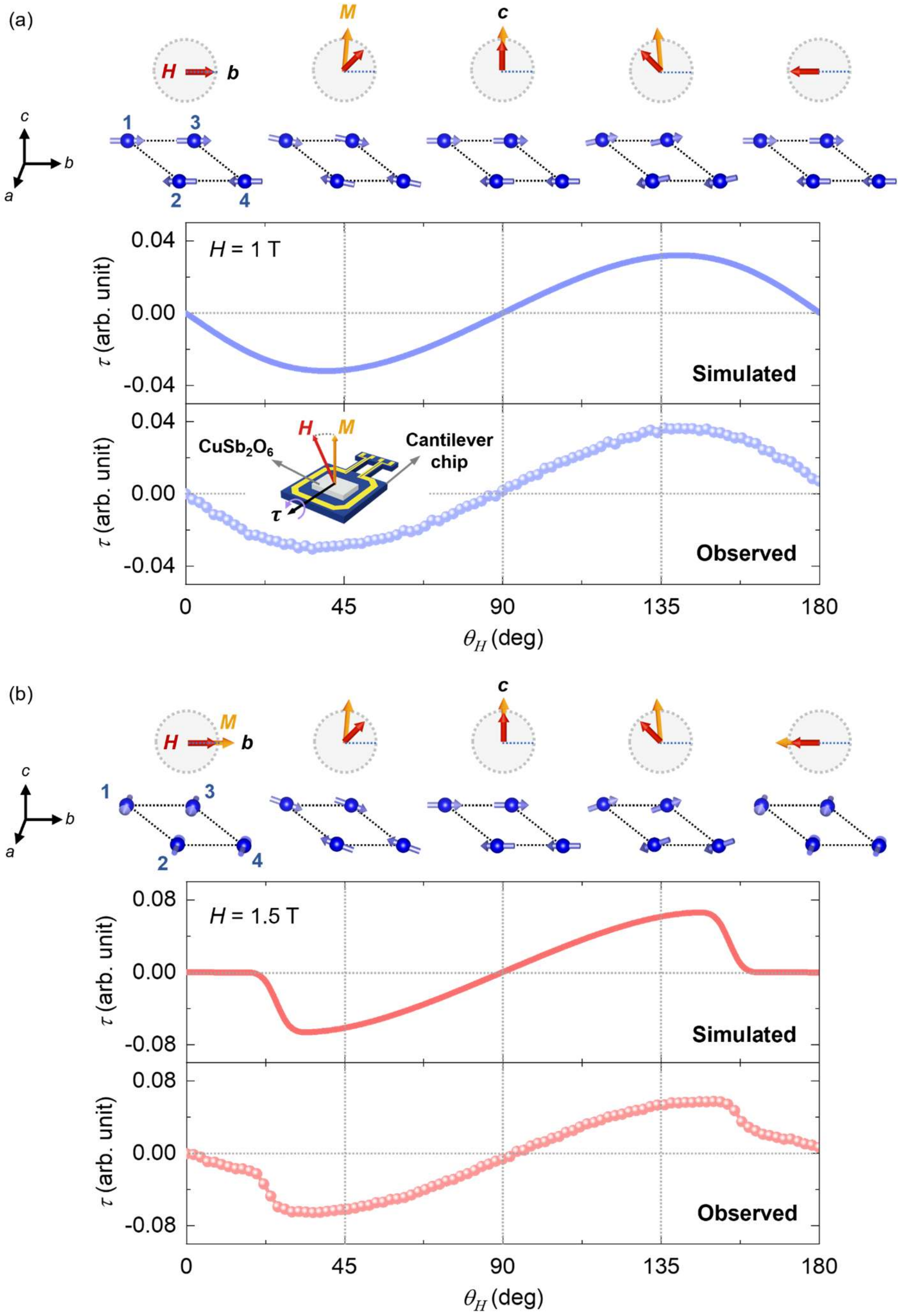

FIG. 5. Angular dependence of magnetic torque in $CuSb_2O_6$ below and above the easy-axis spin-flop field. Calculated and measured torque are compared at (a) $H = 1\ \mathrm{T}$ and (b) $H = 1.5\ \mathrm{T}$ as the field rotates in the *bc* plane. The rotation angle $\theta_H$ is measured from $+b$ toward $+c$, with $H//c$ at 90° and $\mathrm{H}//{-b}$ at 180°. In each panel, the upper trace shows the torque calculated with the embedded four-spin Hamiltonian calibrated to magnetization, and the lower trace shows the cantilever measurement. No parameters were refitted to the torque data. The schematics show the calculated spin configurations at the five indicated angles. Red and orange arrows denote the applied field and net magnetization, respectively. At 1 T, the torque varies

smoothly and changes sign near 90°. At 1.5 T, both calculation and experiment show sharper changes as the field rotates toward or away from the easy $b$ axis. The inset in (a) illustrates the measurement geometry.

# APPENDIX A: CRYSTAL DOMAINS AND MAGNETIC MEASUREMENTS

Single crystals of $CuSb_2O_6$ were grown by chemical vapor transport using $TeCl_4$ as the transport agent.[32] Temperature-dependent susceptibility and field-dependent magnetization were measured with a vibrating sample magnetometer in a Physical Property Measurement System (Quantum Design). Magnetic torque was measured using a calibrated cantilever chip (P109A, Quantum Design) on a single-axis rotator. For the torque measurements in Fig. 5, the field was rotated in the *bc* plane, with $\theta_H$ measured from *b* toward *c*.

The structural transition near 380 K produces a monoclinic phase with crystallographic twins that differ in the orientation of the Jahn–Teller distortion of the $CuO_6$ octahedra.[17,20,30,32] Figure 6 illustrates the two distortion variants. A field applied along the easy *b* axis of the majority twin probes a different crystallographic direction in the minority twin.[20,30] For the four-spin calculation in Fig. 3(a), we therefore evaluate the magnetization of each twin in its own crystal frame and project it onto the applied field direction. We average these projections with weights of 0.85 for the majority twin and 0.15 for the minority twin to compare with the magnetization measured at 2 K [Fig. 3(b)].

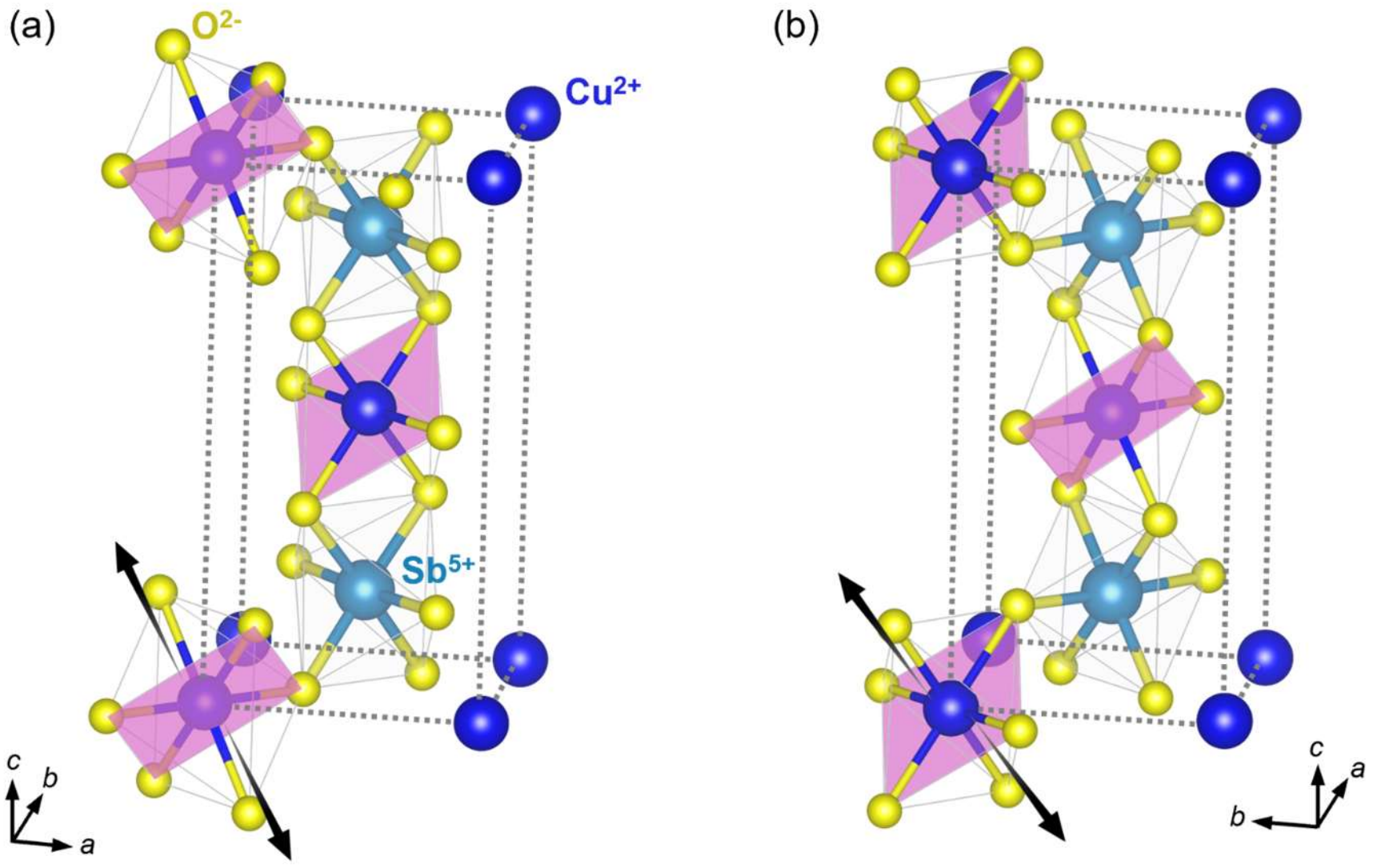

FIG. 6. Crystallographic twin domains in monoclinic $CuSb_2O_6$. (a),(b) The two twin variants show different orientations of the Jahn–Teller-elongated $CuO_6$ octahedra. Pink planes mark the four equatorial oxygen sites. Black arrows indicate the elongation axes, which are tilted by approximately 90° from the normals to the corresponding planes. Blue, yellow, and teal spheres

denote $Cu^{2+}$, $O^{2-}$, and $Sb^{5+}$ ions, respectively. The crystallographic axes are shown for each variant.

Figure 7 shows the susceptibility measured on warming in 0.5 T after zero-field cooling, with the field applied along $a$, $b$, and $c$ axes. All three curves exhibit a broad maximum near 60 K, consistent with short-range correlations along the antiferromagnetic spin-1/2 chains.[17,32,41] Below $T_N = 8.5$ K, the susceptibility drops most strongly for $H//b$, decreases less for $H//a$, and remains comparatively large for $H//c$.[17,18,30,32] This directional dependence is consistent with $b$ as the easy spin axis of the majority twin, while the dominant exchange paths run along the layer diagonals [Fig. 1(a)].

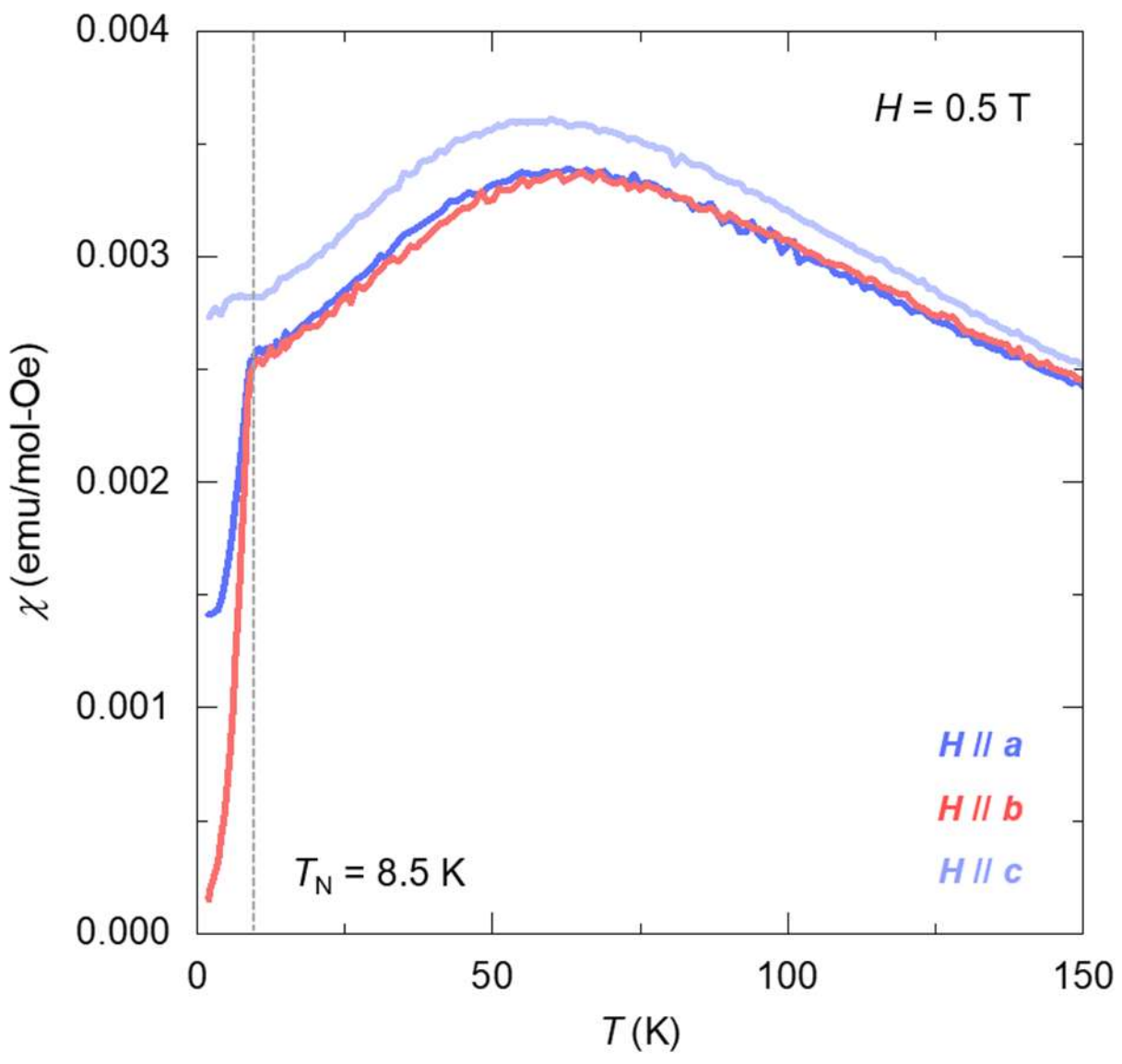

FIG. 7. Temperature dependence of the magnetic susceptibility of $CuSb_2O_6$. The susceptibility $\chi = M/H$ was measured on warming after zero-field cooling, with a field of 0.5 T applied along each crystallographic axis. The vertical dashed line marks the Néel temperature $T_N = 8.5$ K. Below $T_N$, the susceptibility decreases most strongly for $H//b$, consistent with the $b$-axis easy direction of the majority twin.

## APPENDIX B: CLUSTER HAMILTONIAN AND SYMMETRY OF THE BOND-QUADRUPOLAR ANISOTROPY

We use a Cartesian spin frame with $X//a^*$, $Y//b$, and $Z//c$. Each $Cu^{2+}$ spin is represented by one qubit, with $\boldsymbol{S}_i = \boldsymbol{\sigma}_i/2 = (X_i, Y_i, Z_i)/2$, where $X_i$, $Y_i$, and $Z_i$ are Pauli operators. For the open four-site cluster in Fig. 1(a), the internal cluster Hamiltonian for a field applied along $b$ is

$$H_c = \frac{J_{ab}}{4}\left[(X_1X_2 + Y_1Y_2 + Z_1Z_2) + (X_3X_4 + Y_3Y_4 + Z_3Z_4)\right]$$

$$+\frac{J_b}{4}\left[(X_1X_3 + Y_1Y_3 + Z_1Z_3) + (X_2X_4 + Y_2Y_4 + Z_2Z_4)\right]$$

$$+\frac{J_a}{4}(X_2X_3 + Y_2Y_3 + Z_2Z_3) - \frac{g\mu_{\mathrm{B}}H_b}{2}\sum_{i=1}^{4} Y_i$$

$$+K_1Q_1 + K_2Q_2 + K_3Q_3. \tag{B1}$$

The Zeeman term couples $H_b$ to the spin component $Y_i/2$, with $g = 2$ and the field expressed in tesla. For the torque calculation in Fig. 5, the field rotates from *b* toward *c* in the *bc* plane. We replace $H_bY_i$ in Eq. (B1) by $H(Y_i \cos\theta_H + Z_i \sin\theta_H)$.

The dominant diagonal exchange $J_{ab}$ acts on bonds $(1,2)$ and $(3,4)$. The *b*-axis exchange $J_b$ acts on $(1,3)$ and $(2,4)$, and the *a*-axis exchange $J_a$ acts on $(2,3)$. Each internal bond is counted once. In this four-site geometry, the effective coupling $J'_{ab}$ on the other diagonal enters through the boundary term described in Appendix C. The factors of $1/4$ in the exchange terms follow from the spin-to-Pauli mapping. The coefficients $K_\mu$ multiply the Pauli products defined below and already include this spin normalization.

We place the MCA on the set $\mathcal{B}_{\mathrm{diag}}$ of strong diagonal bonds inside the cluster.[33,34] The three bond-quadrupolar operators introduced in Sec. II B are

$$Q_1 = \sum_{\langle ij\rangle\in\mathcal{B}_{\mathrm{diag}}} \left(X_iX_j - Y_iY_j\right),$$

$$Q_2 = \sum_{\langle ij\rangle\in\mathcal{B}_{\mathrm{diag}}} \left(X_iZ_j + Z_iX_j\right),$$

$$Q_3 = \sum_{\langle ij\rangle\in\mathcal{B}_{\mathrm{diag}}} \left(2Z_iZ_j - X_iX_j - Y_iY_j\right) \tag{B2}$$

For the four-site cluster, $\mathcal{B}_{\mathrm{diag}} = \{(1,2),(3,4)\}$. The coefficient 2 in $Q_3$ makes this combination traceless in spin space and is unrelated to bond multiplicity.

The $2_1$ screw of the monoclinic space group $P2_1/n$ maps a strong diagonal bond in one Cu layer onto a symmetry-related bond in the other.[17,29] Its translational part changes the bond position, while its rotational part takes $(X,Y,Z)$ to $(-X,Y,-Z)$. The diagonal products $XX$, $YY$, and $ZZ$ are unchanged. The mixed term $XZ + ZX$ is also unchanged because both $X$ and $Z$ reverse sign. By contrast, $XY + YX$ and $YZ + ZY$ reverse sign. These last two terms are absent in our model because we assign the same symmetric tensor to symmetry-related strong bonds in a common spin frame. The reflection part of the *n*-glide has the same action on the axial spin components, and inversion leaves them unchanged. Neither imposes an additional restriction in this sector.

The isotropic combination $XX + YY + ZZ$ is invariant under a common rotation of the two spins and is included in the Heisenberg exchange. The remaining anisotropy on a representative strong bond is

$$h_{ij}^{\mathrm{ST}} = \boldsymbol{\sigma}_i^{\mathrm{T}} \Gamma^{\mathrm{ST}} \boldsymbol{\sigma}_j, \qquad \Gamma^{\mathrm{ST}} = \begin{pmatrix} K_1 - K_3 & 0 & K_2 \\ 0 & -K_1 - K_3 & 0 \\ K_2 & 0 & 2K_3 \end{pmatrix}, \tag{B3}$$

where ST denotes symmetric and traceless. The $XX$ and $YY$ entries, denoted by $\gamma_x$ and $\gamma_y$, fix the $ZZ$ entry at $-(\gamma_x + \gamma_y)$. The only independent off-diagonal entry is $\gamma_{xz}$. These three entries uniquely determine the coefficients in Eq. (B1),

$$K_1 = \frac{\gamma_x - \gamma_y}{2}, \quad K_2 = \gamma_{xz}, \quad K_3 = -\frac{\gamma_x + \gamma_y}{2}. \tag{B4}$$

Thus, $Q_1$, $Q_2$, and $Q_3$ form a complete basis for the uniform symmetric traceless anisotropy on the selected strong bonds. Antisymmetric exchange and terms whose coefficients alternate between symmetry-related bonds lie outside this construction. Crystal symmetry fixes the allowed operator combinations. The fitted coefficients collectively reflect orbital mixing, spin–orbit coupling, and the local ligand environment.[16,20]

For the four-site model, the exchange parameters in meV are $J_{ab} = 4.767$, $J'_{ab} = 0.916$, $J_a = -0.076$, and $J_b = -0.080$. The MCA coefficients in meV in the Pauli normalization of Eq. (B2) are $K_1 = -3.096 \times 10^{-4}$, $K_2 = 1.401 \times 10^{-6}$, and $K_3 = -5.879 \times 10^{-4}$. The easy-axis coefficient therefore has magnitude $|K_1|/J_{ab} = 0.0065\%$. We use the same parameters for the angular torque calculation without further fitting.

## APPENDIX C: PAIR-CORRELATED ANSATZ AND SELF-CONSISTENT MAGNETIC EMBEDDING

For the four-site cluster in Fig. 1(c), the circuit in Fig. 2 prepares the pair states $|\chi_1\rangle$ and $|\chi_2\rangle$ on the strong diagonal bonds $(1,2)$ and $(3,4)$, respectively. Independent rotations of the four spins then give the cluster state

$$|\Psi\rangle = \left[ \bigotimes_{i=1}^{4} R_z(\varphi_i) R_y(\theta_i) \right] (|\chi_1\rangle \otimes |\chi_2\rangle). \tag{C1}$$

For the pair state defined in Sec. II C, the single-spin reduced density matrix has eigenvalues $\cos \alpha_p/2$ and $\sin \alpha_p/2$. The local moment magnitude on either site of pair $p$ is therefore $|\cos \alpha_p|/2$ in spin units. For each pair, the angle $\alpha_p$ determines the magnitude of each local moment and the degree of entanglement. The subsequent single-qubit rotations orient the moments relative to the crystal axes without changing either quantity. The ansatz allows entanglement within each strong-bond pair, but not between the two pairs.

The embedded Hamiltonian is $\mathcal{H} = H_c + H_{\text{emb}}[\boldsymbol{m}]$, where $H_c$ is given in Eq. (B1). On each exchange bond crossing the cluster boundary, the interior spin remains a quantum operator and the exterior spin is represented by its sublattice moment.[36,37] The embedding term is

$$H_{\text{emb}}[\boldsymbol{m}] = \sum_{(i,j) \in \partial C} J_{ij} \boldsymbol{S}_i \cdot \boldsymbol{m}_j . \tag{C2}$$

Here $\partial C$ contains each bond connecting an interior site $i$ to an exterior site $j$ once. Each exterior site carries the moment of its equivalent cluster sublattice.

For site 1 in Fig. 1(c), grouping the exterior neighbors by sublattice gives

$$H_{\text{emb},1} = \boldsymbol{S}_1 \cdot [(J_{ab} + 2J'_{ab} \boldsymbol{m}_2) + J_b \boldsymbol{m}_3 + 2J_a \boldsymbol{m}_4]. \tag{C3}$$

The strong diagonal neighbor and the two weak diagonal neighbors belong to sublattice 2 and therefore carry the same moment $\boldsymbol{m}_2$. The *b*-axis neighbor carries $\boldsymbol{m}_3$, and the two *a*-axis neighbors carry $\boldsymbol{m}_4$. The factors of two count distinct exterior neighbors. The boundary term contains exchange only. The explicit MCA operators act on the strong bonds inside the cluster.

At each applied field, the inner loop in Fig. 2 minimizes $\langle \Psi | \mathcal{H} | \Psi \rangle$ at fixed boundary moments using the Nelder–Mead optimizer.[42] The variational parameters are the pair angles $\alpha_p$, $\delta_p$ and the local rotation angles $\theta_i$, $\varphi_i$. Product-state calculations use the same Hamiltonian parameters with the state restricted to independent spins. After each minimization, the optimized spin expectation values provide new estimates $\widetilde{\boldsymbol{m}}_j^{(n)}$ for the boundary moments. The outer loop mixes these estimates with the input moments according to

$$\boldsymbol{m}_j^{(n+1)} = (1 - \eta) \boldsymbol{m}_j^{(n)} + \eta \widetilde{\boldsymbol{m}}_j^{(n)}, \qquad 0 < \eta < 1. \tag{C4}$$

The residual is the largest difference, in vector norm, between an input boundary moment and its cluster estimate before mixing. At self-consistency, each input moment agrees with its corresponding cluster estimate within the convergence tolerance.

The full embedding term enters the state optimization. When calculating the lattice energy per spin, however, we assign half of each boundary-bond energy to each of the two clusters that share the bond. For a cluster of $N$ spins, the lattice energy per spin $e_{\mathrm{latt}}$ and the *b*-axis magnetization per $Cu^{2+}$ ion are

$$e_{\mathrm{latt}} = \frac{1}{N}\left(\langle H_c \rangle + \frac{1}{2}\langle H_{\mathrm{emb}} \rangle\right), \qquad M_b = \frac{g\mu_{\mathrm{B}}}{2N}\sum_{i \in C}\langle Y_i \rangle . \tag{C5}$$

Both quantities are evaluated in the converged cluster state. For the torque calculation in Sec. V, we obtain the magnetization components from the self-consistent state at each field angle using the same spin normalization.

# APPENDIX D: QUANTUM AMPLITUDE ESTIMATION FOR PAULI EXPECTATION VALUES

## 1. Marked probability and conventional Grover circuit

We use maximum-likelihood quantum amplitude estimation (QAE) without an explicit phase-estimation register.[38,39] For a target Pauli string $P$, we mark the eigenspace with eigenvalue $-1$. The optimized variational state can be written in terms of its normalized components in the two eigenspaces of $P$ as

$$|\Psi\rangle = \sin\vartheta\,|\psi_-\rangle + \cos\vartheta|\psi_+\rangle, \qquad 0 \le \vartheta \le \frac{\pi}{2}. \tag{D1}$$

The probability of a marked outcome is $p_0 = \sin^2\vartheta$, giving

$$\langle P \rangle = 1 - 2\sin^2\vartheta. \tag{D2}$$

Figure 8(a) illustrates the two reflections used in amplitude amplification.[43] Let $\mathcal{A}$ prepare the variational state from the all-zero state, so that $|\Psi\rangle = \mathcal{A}|0^N\rangle$. We define

$$S_0 = I - 2|0^N\rangle\langle 0^N|, \qquad S_\chi = P, \quad Q = \mathcal{A}\, S_0\, \mathcal{A}^\dagger S_\chi. \tag{D3}$$

The oracle $S_\chi$ reverses the sign of the marked component. The second reflection is $\mathcal{A}\, S_0\, \mathcal{A}^\dagger = I - 2|\Psi\rangle\langle\Psi|$. With this sign convention, the state at Grover power $k$ is

$$Q^k|\Psi\rangle = (-1)^k\left[\sin\left((2k+1)\vartheta\right)|\psi_-\rangle + \cos\left((2k+1)\vartheta\right)|\psi_+\rangle\right]. \tag{D4}$$

The factor $(-1)^k$ is a global phase. The marked-outcome probability is therefore

$$P_k(\vartheta) = sin^2\left((2k+1)\vartheta\right). \tag{D5}$$

Figure 8(b) shows one conventional Grover iteration for the four-qubit example $P = X_1X_2$. Applying $X$ to each of the first two qubits implements the Pauli oracle. A marked outcome is obtained when the two measured $X$ eigenvalues have opposite signs. The oracle requires only single-qubit gates, whereas the conventional implementation of $S_0$ uses a multicontrolled phase inversion. For readout in the $X$ basis, we apply a Hadamard gate before measurement. For the $Y$ basis, we apply $S^\dagger$ followed by a Hadamard gate. No rotation is needed for the $Z$ basis. Figure 8 illustrates the sequential Grover circuit. The processor measurements in Fig. 3(e) use the recurrence-based state preparation described below.

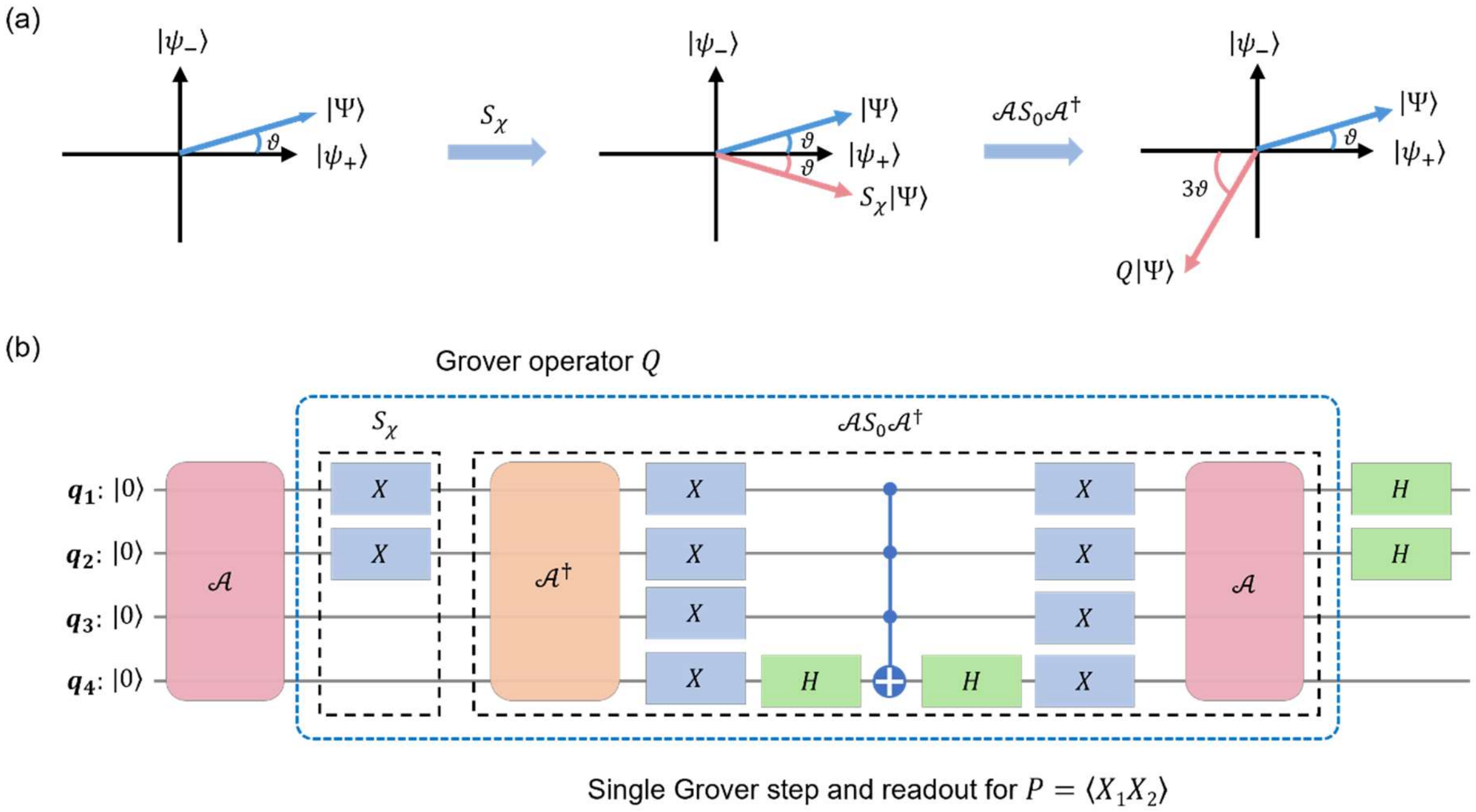

FIG. 8. Geometry and circuit for one Grover amplification step in Pauli readout. (a) The prepared state $|\Psi\rangle$ makes an angle $\vartheta$ with the $|\psi_+\rangle$ axis. The states $|\psi_+\rangle$ and $|\psi_-\rangle$ are its normalized components in the $+1$ and $-1$ eigenspaces of the target Pauli operator $P$. The oracle $S_\chi = P$ reverses the sign of the marked component $|\psi_-\rangle$. The second reflection, $\mathcal{A} S_0 \mathcal{A}^\dagger$, completes the Grover step and changes the marked-outcome probability from $\sin^2\vartheta$ to $\sin^2 3\vartheta$. The overall minus sign in $Q|\Psi\rangle$, shown in the rightmost diagram, does not affect this probability. (b) Conventional four-qubit circuit for $P = X_1X_2$. The circuit $\mathcal{A}$ prepares $|\Psi\rangle$, and the dashed blue box implements one Grover step $Q = \mathcal{A} S_0 \mathcal{A}^\dagger S_\chi$. Two single-qubit $X$ gates implement the oracle, while $S_0$ reverses the sign of the state in which all four qubits are initialized to zero. The final Hadamard gates enable $X$-basis readout on qubits 1 and 2. Opposite outcomes on these qubits identify the marked subspace. For the selected processor measurements, the amplified states were prepared using the recurrence described in the next subsection.

## 2. Recurrence-based state preparation and processor measurements

For a given input state and target observable, the amplified state remains in the span of $|\Psi\rangle$ and $P|\Psi\rangle$. We write

$$Q^k|\Psi\rangle = c_k|\Psi\rangle + d_k S_\chi|\Psi\rangle. \tag{D6}$$

With $s = \langle\Psi|P|\Psi\rangle$, Eq. (D2) gives $Q|\Psi\rangle = -2s|\Psi\rangle + P|\Psi\rangle$ and $QP|\Psi\rangle = -|\Psi\rangle$. The coefficients therefore satisfy

$$c_{k+1} = -2sc_k - d_k, \qquad d_{k+1} = c_k, \quad (c_0, d_0) = (1,0). \tag{D7}$$

We evaluate $s$ classically from the optimized variational state and use the resulting coefficients to construct a circuit for each selected amplified state. This circuit prepares the output for the specified input and observable without implementing $Q^k$ on arbitrary inputs. The subsequent reconstruction of $\langle P\rangle$ uses the measured outcome counts.

For the representative four-qubit circuit, the sequential construction required 44 two-qubit gates at $k = 1$ and 3,068 at $k = 64$. Recurrence-based preparation used two two-qubit gates and 30 single-qubit gates at each of the seven nonzero powers tested. These counts refer to individual compiled circuits for this example and exclude the classical cost of constructing them.

We evaluated readout using noiseless finite-shot simulations in Qiskit Aer, a device-calibrated noise model for *ibm_phoenix*, and selected measurements on four qubits of the 120-qubit *ibm_phoenix* superconducting processor.[40] At the highest setting, the circuit prepared the amplified state corresponding to $k = 64$ without executing 64 sequential Grover iterations. The processor measurements thus test amplified-state preparation and readout for known variational states at selected magnetic fields.

## 3. Maximum-likelihood estimation and measurement budgets

We use the unamplified setting $k_0 = 0$ and the amplification powers $k_m = 2^{m-1}$ for $m = 1, \cdots, L$. If $h_m$ marked outcomes are recorded in $N_{\text{shot}}$ shots at setting $m$, the joint likelihood is, up to factors independent of $\vartheta$,[38,39]

$$\mathcal{L}(\vartheta) = \prod_{m=0}^{L} \left[p_{k_m}(\vartheta)\right]^{h_m} \left[1 - p_{k_m}(\vartheta)\right]^{N_{\text{shot}} - h_m}. \tag{D8}$$

We maximize $\mathcal{L}$ over $0 \leq \vartheta \leq \pi/2$ and insert the fitted angle into Eq. (D1). Combining several powers helps distinguish angles that give the same marked probability at a single high power. For the magnetization, the target observables are the site projections $Y_i$ entering Eq. (C5).

Direct sampling corresponds to $L = 0$.

For each Pauli observable, the local Fisher information quantifies how well the measurement outcomes distinguish nearby values of the angle $\vartheta$.[38,39,44] For ideal measurements with $N_{\mathrm{shot}}$ independent shots at each amplification setting, it is given by

$$I_{\vartheta} = 4N_{\mathrm{shot}} \sum_{m=0}^{L} (2k_m + 1)^2 . \tag{D9}$$

Higher Grover powers make the outcome probabilities more sensitive to small changes in $\vartheta$, while lower powers help distinguish angles that give the same probability at a higher power. For a fixed schedule, increasing $N_{\mathrm{shot}}$ reduces the ideal uncertainty bound $1/\sqrt{I_{\vartheta}}$ as $N_{\mathrm{shot}}^{-1/2}$.[45,46] At fixed $N_{\mathrm{shot}}$, extending the schedule to successively higher powers of two makes this bound approach a $1/N_q$ dependence. These scalings provide reference slopes for the magnetization RMSE in Fig. 3(f), where $N_q$ denotes the equivalent query count for sequential Grover amplification.

The actual shot count and the equivalent sequential-query count describe different resources. With equal shots per setting, the number of circuit executions per target observable is $(L + 1)N_{\mathrm{shot}}$. In a conventional sequential circuit, the initial state preparation uses one call to $\mathcal{A}$, and each Grover iteration uses one additional call each to $\mathcal{A}$ and $\mathcal{A}^{\dagger}$. Summed over all settings, the corresponding query count is

$$N_q = N_{\mathrm{shot}} \sum_{m=0}^{L} (2k_m + 1) = N_{\mathrm{shot}}(2^{L+1} + L - 1). \tag{D10}$$

For the magnetization calculations, $N_{\mathrm{shot}} = 10{,}000$ denotes the shots per setting and per target observable. At $L = 7$, the eight settings $k = 0, 1, 2, 4, 8, 16, 32, 64$ require 80,000 circuit executions per observable. Equation (D10) gives $N_q = 2.62 \times 10^6$. For the recurrence-based circuits, $N_q$ is the equivalent sequential budget plotted in Fig. 3(f), not the number of operations executed on the processor.

Figure 3(f) reports the root-mean-square error in $M_b$ relative to the statevector magnetization over the same field points. This measures reconstruction of the magnetic signal for the specified variational states. The reference slopes illustrate the ideal resource dependences above. The empirical RMSE can also reflect finite-sample bias, ambiguity between likelihood peaks, and propagation of the site-estimation errors into $M_b$.[47]

# APPENDIX E: ISOLATED CLUSTERS AT MATCHED HAMILTONIAN PARAMETERS

To isolate the effect of the magnetic environment, we retain the internal Hamiltonian of each embedded cluster in Fig. 4 and remove only $H_{\mathrm{emb}}$. Figure 9 shows the resulting zero-field calculations for open clusters of $N = 4, 8,$ and $12$ spins. At each size, the internal exchange and MCA coefficients are unchanged, and no parameters are refitted for the isolated calculation. Both the product and pair-correlated ansätze are evaluated for $H_c$. With no boundary term, Eq. (C5) reduces to $e_{\mathrm{latt}} = \langle H_c \rangle / N$.

The pair-correlated state has lower energy per spin than the product state at all three sizes [Fig. 9(a)]. For the product state, the strong-bond correlation $\langle \boldsymbol{S}_1 \cdot \boldsymbol{S}_2 \rangle$ remains close to $-1/4$. For the correlated state, it is close to the singlet value of $-3/4$ at $N = 4$ and approximately $-0.68$ at $N = 8$ and $12$ [Fig. 9(b)]. Despite these strong correlations, the site-1 moment $|\langle \boldsymbol{S}_1 \rangle|$ remains below approximately $10^{-3}$ in spin units for all three isolated correlated clusters [Fig. 9(c)].

The four-spin results illustrate what changes when the same internal bonds are coupled to the ordered environment. Without embedding, the strong bond is nearly a singlet and its local moment is negligible. With embedding, the bond correlation is approximately $-0.61$ and the local moment is approximately $0.35$ [Figs. 4(e) and 4(f)]. The boundary field therefore permits appreciable local polarization while the bond correlation remains below the separable-state bound of $-1/4$. This comparison identifies the role of embedding in representing an ordered domain. A nearly vanishing one-site moment in a finite isolated cluster does not by itself exclude long-range order in the bulk material.[48]

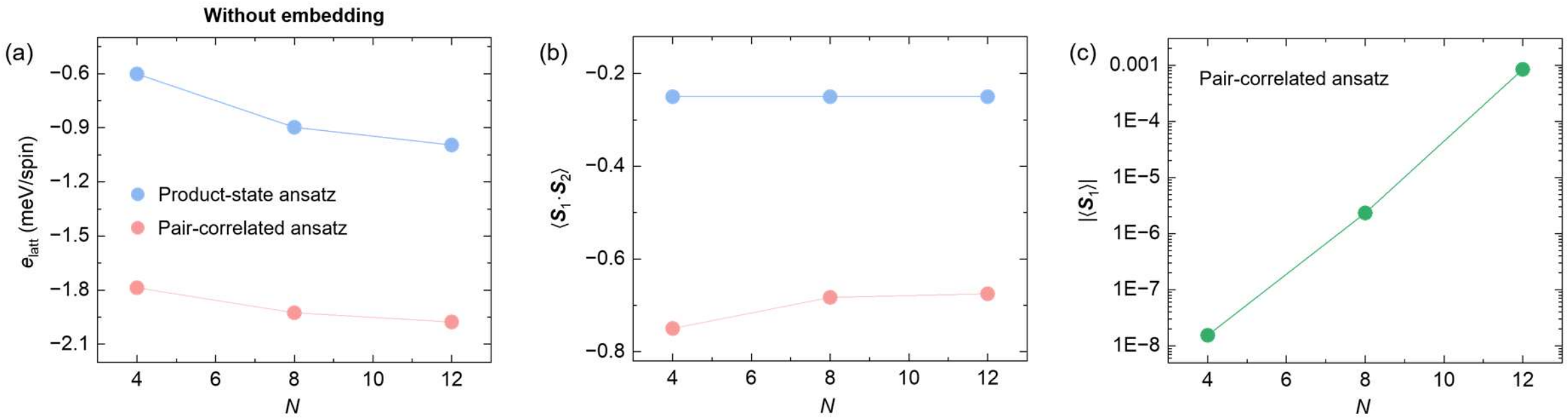

FIG. 9. Zero-field energy, pair correlations, and local moments in isolated $CuSb_2O_6$ clusters. For each cluster size $N = 4, 8, 12$, the embedding term $H_{\mathrm{emb}}$ was removed while the internal

Hamiltonian parameters were retained from the corresponding embedded calculation in Fig. 4, without refitting. (a) Energy per spin $e_{\mathrm{latt}}$ for the product-state and pair-correlated ansatz. (b) Spin correlation $\langle S_1 \cdot S_2 \rangle$ on a dominant diagonal bond. The product state gives $-1/4$ at all three sizes, whereas the pair-correlated state gives more negative values, reaching approximately the singlet value of $-3/4$ for the four-site cluster. (c) Local moment $|\langle S_1 \rangle|$ for the pair-correlated ansatz, shown on a logarithmic scale. Strong antiferromagnetic pair correlations persist without embedding, but the local moment remains below $10^{-3}$ at all three sizes, compared with values above $0.3$ in the embedded clusters [Fig. 4(f)].